\documentclass[letterpaper,twocolumn,10pt]{article}
\usepackage{algorithm,algorithmic}
\usepackage{usenix}
\usepackage{amsmath,amsfonts}
\usepackage{graphicx}
\usepackage{array,booktabs,multirow}
\usepackage{colortbl}
\definecolor{nsdiblue}{HTML}{EAF2FF}
\definecolor{nsditeal}{HTML}{E7F8F7}
\definecolor{nsdigreen}{HTML}{EAF8F0}
\definecolor{nsdiorange}{HTML}{FFF1E4}
\definecolor{nsdigray}{HTML}{F3F6F9}
\definecolor{nsdinavy}{HTML}{102A43}
\usepackage{tikz}
\usetikzlibrary{positioning,arrows.meta,fit}

\usepackage[most]{tcolorbox}
\usepackage{xcolor}

\definecolor{questionblue}{RGB}{45,82,122}
\definecolor{questionbg}{RGB}{247,248,250}
\newtcolorbox{researchquestion}{
  enhanced,
  colback=questionbg,
  colframe=questionblue,
  boxrule=0pt,
  leftrule=2.2pt,
  arc=1.5pt,
  left=10pt,
  right=10pt,
  top=8pt,
  bottom=8pt,
  before skip=8pt,
  after skip=8pt
}

\begin{document}
\raggedbottom

\date{}

\author{Stefan~Behfar, Chunlin~Tian, and Richard~Mortier%
\thanks{S.~Behfar and R.~Mortier are with the Department of Computer Science and Technology, University of Cambridge, Cambridge, UK (e-mail: skb67@cam.ac.uk; rmm1002@cam.ac.uk).}%
\thanks{C.~Tian is with the National University of Singapore, Singapore (e-mail: tianclin@nus.edu.sg).}%
}

\title{\Large \bf \texttt{TradeFL}: Coordinating Resource Trade-offs in Federated Edge Systems}



\maketitle

\begin{abstract}
Federated edge systems combine decisions about client participation, model adaptation, and execution placement, but independently optimized decisions can conflict over shared memory, compute, energy, and network capacity. We present TradeFL, a runtime that coordinates these decisions through a common interface describing their resource demands, dependencies, and mandatory requirements. TradeFL combines compatible alternatives, rejects those predicted to violate resource or deployment constraints, and ranks the remainder by expected utility minus dynamically priced resource cost. After execution, measured resource use corrects demand estimates and updates prices as conditions change. We evaluate TradeFL using measured resource and accuracy results from several training configurations, offline replay over completed runs, and controlled federated training. In replay, TradeFL eliminates the deadline and memory violations incurred by independent scheduling, reducing both rates from 33.3\% to zero. Across six online configurations, it matches the highest mean test utility among evaluated schedulers in different model configurations. These results demonstrate the value of policy coordination for managing feasibility and resource trade-offs in federated edge systems.
\end{abstract}

\section{Introduction}

Federated edge systems increasingly combine multiple mechanisms to train models under heterogeneous resource constraints. Client-selection policies determine which devices participate based on data utility, availability, and execution speed~\cite{nishio2019fedcs,lai2021oort,shin2022fedbalancer}. Parameter-efficient adaptation reduces trainable model state~\cite{hu2022lora}, while memory management and model partitioning offer alternative ways to execute models on constrained devices~\cite{rhu2016vdnn,patil2022poet,kang2017neurosurgeon,he2019bottlenet}. These mechanisms affect overlapping resources: selecting clients changes compute and communication demand, adapting a model changes its memory footprint, and partitioning moves computation and data across device and server boundaries. Their combined execution therefore requires decisions that account for these interactions.

Consider a client selector that favors a device for its useful data and short estimated training time, as in utility-aware participant selection~\cite{lai2021oort}. The selected training configuration may nevertheless exceed that device's available memory. Rematerialization can reduce memory use by introducing additional computation~\cite{patil2022poet}, while model partitioning can move computation off the device at the cost of intermediate-data transfers~\cite{kang2017neurosurgeon,he2019bottlenet}. Either choice changes the resource assumptions behind the original selection. When several selected devices share an uplink or execution endpoint, these choices also interact across clients. \textit{The coordination problem is to determine which combinations can execute together and which provide the best trade-off under the available resources.}

Existing systems address important subsets of these decisions. Federated optimizers improve convergence under statistical heterogeneity and reduce aggregation costs~\cite{mcmahan2017communication,li2020fedprox,karimireddy2020scaffold,wang2020fednova,reisizadeh2020fedpaq}. Client-selection and heterogeneous-training systems incorporate device speed, data utility, and model capacity~\cite{nishio2019fedcs,chai2020tifl,lai2021oort,shin2022fedbalancer,diao2021heterofl}. Memory systems coordinate tensor placement, swapping, and recomputation~\cite{rhu2016vdnn,wang2018superneurons,peng2020capuchin,huang2020swapadvisor,patil2022poet}, while cloud--edge systems adapt execution partitions to resource and network conditions~\cite{kang2017neurosurgeon,he2019bottlenet,laskaridis2020spinn}. Joint optimization also extends across tasks: Ekya coordinates inference and retraining under shared resource budgets~\cite{bhardwaj2022ekya}. These systems motivate coordinated decisions, but integrating their mechanisms as independently developed modules requires an explicit representation of dependencies, execution requirements, and combined resource demand.
We identify three requirements for this coordination layer. First, it must establish compatibility: selected actions must agree on model state and placement, satisfy capability dependencies, and respect mutual exclusions. Second, it must check feasibility against hard constraints, including memory capacity, deadlines, and infrastructure availability. Third, it must compare feasible alternatives across heterogeneous resources. Resource pricing provides an established basis for expressing scarcity and comparing competing demands~\cite{kelly1998shadow,shah2017ranking,balseiro2020dual}, but pricing alone does not establish whether independently proposed actions can execute together. Compatibility and feasibility must therefore be resolved before utility and resource cost determine the selected plan.

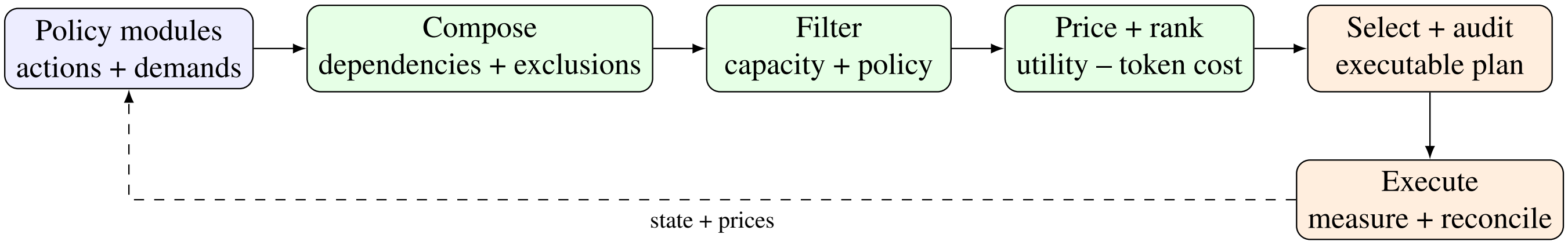
\begin{figure*}[!t]
\centering
\resizebox{\textwidth}{!}{%
\begin{tikzpicture}[font=\small, node distance=0.55cm, >=latex]
\tikzstyle{module}=[draw, rounded corners, align=center, minimum width=2.45cm, minimum height=0.65cm, fill=blue!7]
\tikzstyle{stage}=[draw, rounded corners, align=center, minimum width=2.55cm, minimum height=0.65cm, fill=green!10]
\tikzstyle{result}=[draw, rounded corners, align=center, minimum width=2.55cm, minimum height=0.65cm, fill=orange!13]

\node[module] (actions) {Policy modules\\actions + demands};
\node[stage, right=of actions] (compose) {Compose\\dependencies + exclusions};
\node[stage, right=of compose] (feasible) {Filter\\capacity + policy};
\node[stage, right=of feasible] (price) {Price + rank\\utility -- token cost};
\node[result, right=of price] (select) {Select + audit\\executable plan};
\node[result, below=0.7cm of select] (execute) {Execute\\measure + reconcile};

\draw[->] (actions) -- (compose);
\draw[->] (compose) -- (feasible);
\draw[->] (feasible) -- (price);
\draw[->] (price) -- (select);
\draw[->] (select) -- (execute);
\draw[->, dashed] (execute.west) -| node[pos=0.25,below,font=\scriptsize]{state + prices} (actions.south);
\end{tikzpicture}%
}
\vspace{-2em}
\caption{TradeFL decision loop. The runtime composes candidate actions, checks compatibility and predicted feasibility, and ranks admitted plans using Resource Tokens. Execution measurements support demand reconciliation and state and price updates for subsequent decisions.}
\label{fig:TradeFL_architecture}
\vspace{-2em}
\end{figure*}

We present TradeFL, a coordination runtime that implements these requirements through a common action contract and a staged decision pipeline. Policy modules expose candidate actions with expected utility, physical resource demands, capabilities, dependencies, exclusions, and hard requirements. The runtime composes compatible actions, filters plans that violate predicted resource limits or deployment requirements, and ranks the remaining alternatives using Resource Tokens. These tokens express heterogeneous resource costs under a shared pricing model, allowing selection by expected utility minus resource cost. Execution feedback reconciles predicted and realized demand and updates prices, while an audit trail records selection and rejection reasons. Specialized modules retain their optimization logic, and the runtime coordinates the interactions exposed through their contracts. We evaluate TradeFL using measured model-plan profiles, scheduling replay, and controlled online federated training. In replay, it reduces observed deadline and memory violation rates from 33.3\% to zero relative to independent scheduling. In online comparisons with SOTA baselines, it matches the highest mean test utility in different model configurations. Resource measurements further characterize the energy and communication costs associated with these decisions. The online experiments execute logical clients on a shared accelerator, providing evidence of scheduling behavior and resource trade-offs within this controlled setting. This paper makes three contributions:
\begin{itemize}
    \item A common action contract for expressing the dependencies, resource demands, and execution requirements of independently developed federated edge policies.
    \item A coordination runtime that composes compatible actions, checks hard feasibility, and ranks feasible plans through resource pricing, with auditable executable plan.
    \item A prototype evaluation that examines constraint compliance and utility--resource trade-offs through measured model profiles, scheduling replay, and online training.
\end{itemize}

\section{Coordination Model}
\label{sec:problem}

TradeFL addresses the composition of policy decisions in a federated edge runtime. At each scheduling round, client selection, model adaptation, and execution placement modules propose actions that may consume overlapping resources or impose conflicting execution requirements. The runtime must select a compatible combination of these actions that satisfies the current constraints and balances task utility against resource expenditure. Figure~\ref{fig:TradeFL_architecture} summarizes this decision process: policy modules propose actions, the runtime composes and evaluates candidate plans, and execution feedback informs subsequent decisions.

\paragraph{Runtime state and candidate plans.}
Let $\mathcal{C}$ denote the clients and $\mathcal{M}$ the policy modules. At scheduling round $t$, the runtime observes state $z_t$, including available device and server resources, link conditions, model state, and deployment requirements. Each module $m \in \mathcal{M}$ proposes candidate actions $\mathcal{X}_{m,t}$. A plan $P$ combines actions from these candidates into one execution decision, specifying the participating clients, adaptation configuration, and execution placement.
Not every combination forms a valid plan. Actions must refer to consistent model and execution states, satisfy capability dependencies, and respect mutual exclusions. For example, a partitioned execution action requires a compatible remote endpoint; a participant set must be supported by the selected adaptation and placement configuration. We denote the plans satisfying these compatibility conditions by $\mathcal{P}^{\mathrm{comp}}_t$.

\paragraph{Resource and deployment constraints.}
Let $\mathcal{R}$ index the resource constraints enforced by the runtime. Each constraint is associated with its scope, such as memory on a particular client or bandwidth on a shared link. This distinction prevents spare capacity on one device from compensating for a memory violation on another. For each $r \in \mathcal{R}$, let $A_t^r(z_t)$ be the available budget and $\widehat{d}_t^r(P)$ the predicted demand of plan $P$. Demand aggregation depends on the resource: communication accounts for transfers sharing a link, while peak memory depends on tensor lifetimes and execution overlap.

Let $\mathcal{H}_t$ denote additional hard requirements, including deadlines, minimum quality, and placement restrictions. The runtime admits the plan set
\begin{equation}
\begin{split}
\widehat{\mathcal{P}}^{\mathrm{feas}}_t
= \bigl\{P \in \mathcal{P}^{\mathrm{comp}}_t :\;&
\widehat{d}_t^r(P) \leq A_t^r(z_t)
\quad \forall r \in \mathcal{R},\\
&\widehat{h}_t(P,z_t)=\mathrm{true}
\quad \forall h \in \mathcal{H}_t
\bigr\},
\end{split}
\label{eq:feasible_plans}
\end{equation}
where $\widehat{h}_t$ evaluates a requirement using the current state and, when necessary, predicted execution outcomes. These checks precede utility comparison: a favorable score cannot compensate for a failed hard requirement.

\paragraph{Plan selection.}
For each admitted plan, let $\widehat{U}_t(P)$ denote predicted task utility and $K_t(P)$ its resource cost under the current pricing model. The runtime selects
\begin{equation}
P_t^* =
\arg\max_{P \in \widehat{\mathcal{P}}^{\mathrm{feas}}_t}
\left[\widehat{U}_t(P)-K_t(P)\right].
\label{eq:plan_selection}
\end{equation}
This objective compares resource trade-offs only among admitted plans. Section~\ref{sec:design} describes how Resource Tokens construct $K_t(P)$ from heterogeneous physical demands. If no plan is admitted, the runtime reports the failed requirements and invokes the configured fallback policy.

\paragraph{Execution feedback.}
Admission is based on the information available at decision time; it does not guarantee that realized demand will remain within every budget. After execution, the runtime records realized utility and resource use, reconciles them with its predictions, and updates the state used for subsequent decisions. We therefore evaluate predicted feasibility and observed constraint violations separately. The resulting problem is repeated plan selection under changing resource conditions, with compatibility and hard requirements enforced before resource-aware ranking.

\section{TradeFL Design}
\label{sec:design}

\begin{figure*}[!t]
\centering
\includegraphics[width=\textwidth]{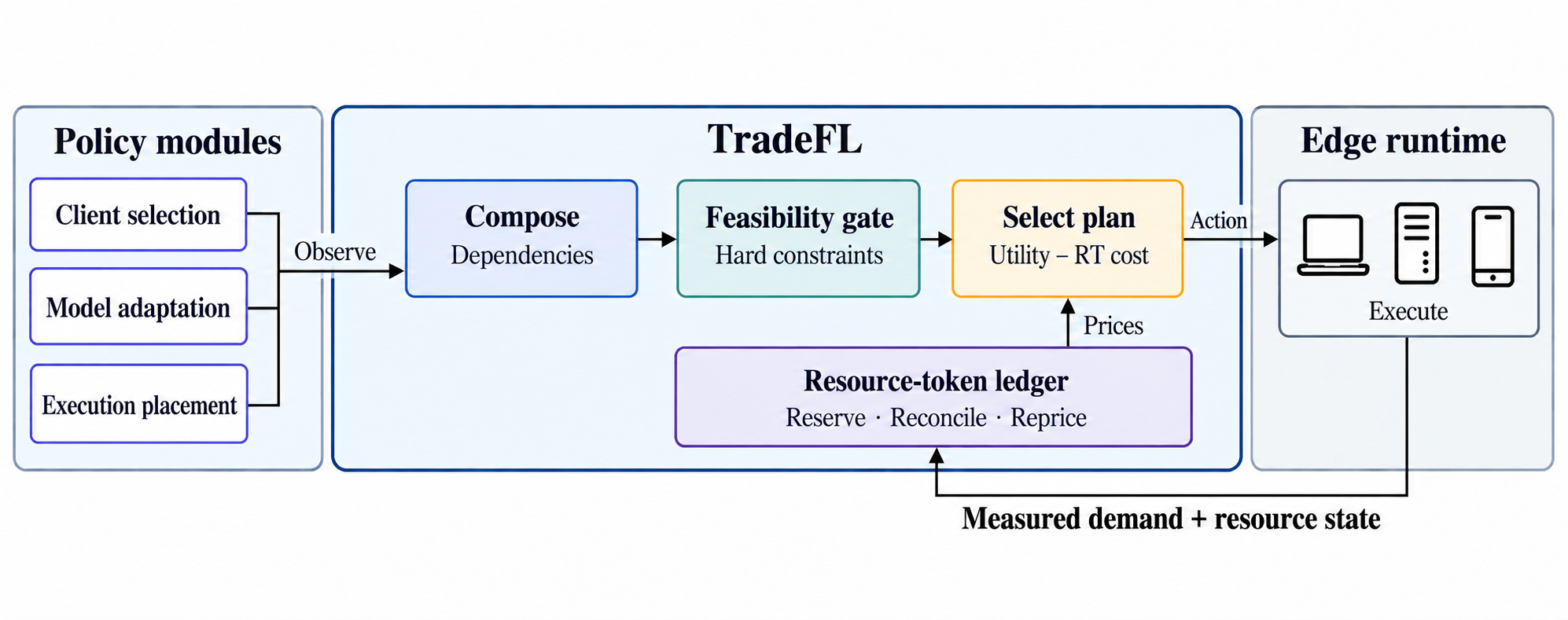}
\vspace{-5em}
\caption{TradeFL framework. Policy modules emit candidate actions to a shared coordination core. TradeFL exposes a common action API, composes and prices feasible plans, and sends one auditable plan to the edge runtime; runtime state and telemetry close the loop.}
\label{fig:TradeFL_framework}
\end{figure*}

TradeFL is a narrow coordination layer between policy modules and the distributed edge runtime. It does not replace client selection, adaptation, partitioning, or communication optimizers. Instead, it gives them one action contract and moves the decisions that require system-wide context into a shared pipeline. Figure~\ref{fig:TradeFL_framework} shows the resulting framework: modules publish candidate actions, the runtime composes and filters them, and the execution path feeds measurements back to the next scheduling round.

\subsection{Action Contract and Plan Composition}

At round $t$, module $m$ submits each candidate as
\begin{equation}
x=\langle m,\theta,\widehat{U},\widehat{\mathbf{d}},\operatorname{req},\operatorname{prov},\operatorname{excl},\mathcal{H},\pi\rangle,
\label{eq:action_interface}
\end{equation}
where $\theta$ identifies the operation and its parameters, $\widehat{U}$ is predicted task utility, and $\widehat{\mathbf{d}}$ is the physical-demand vector. The remaining fields are the required and provided capabilities, mutually exclusive actions, action-specific hard requirements, and provenance (module version, model state, profiler version, and timestamp). Modules report physical quantities rather than precomputed token charges; the runtime can therefore price the same action differently as capacity and scarcity change.
The composition engine first groups actions that refer to the same round, model state, and execution path. It then builds a dependency graph and enumerates only plans in which every required capability has a provider and no exclusion is triggered. A missing provider, conflicting placement, incompatible model state, or unavailable infrastructure produces an explicit rejection reason. This ordering is deliberate: a plan that cannot execute together is removed before any utility or resource score is computed.

\subsection{Feasibility Gate and Resource Tokens}

Let $\mathcal{R}_{\mathrm{phys}}=\{\mathrm{mem},\mathrm{cpu},\mathrm{bw},\mathrm{eng},\mathrm{lat}\}$ denote the supported physical resources. For client $i$, the runtime observes
\begin{equation}
\mathbf{a}_{i,t}=[a_{i,t}^{\mathrm{cpu}},a_{i,t}^{\mathrm{mem}},a_{i,t}^{\mathrm{bw}},a_{i,t}^{\mathrm{eng}},a_{i,t}^{\mathrm{lat}}]
\end{equation}
It converts the capacity and link state into a normalized token-supply indicator
\begin{equation}
Q_{i,t}=\sum_{r\in\mathcal{R}_{\mathrm{phys}}}w_r\phi_r(a_{i,t}^r,s_t)
\end{equation}
where $w_r$ is the deployment weight and $\phi_r$ maps a raw quantity into availability under state $s_t$. Quality is kept out of $Q_{i,t}$; it enters utility or a hard quality floor.
For a composed plan $P$, $\widehat d_t^r(P)$ is its aggregate demand and $A_t^r(z_t)$ is the capacity available in the current state. The runtime rejects a plan when any physical capacity or policy requirement fails:
\begin{equation}
\mathcal{P}_t^{\mathrm{feas}}
=
\left\{
P\in\mathcal{P}_t^{\mathrm{comp}}:
\widehat d_t^r(P)\le A_t^r(z_t)\;\forall r,\;
P\text{ satisfies }\mathcal{H}_t
\right\}.
\end{equation}
Here, $P\text{ satisfies }\mathcal{H}_t$ means that plan $P$ meets every hard requirement. This gate prevents a high-utility plan from compensating for a mandatory memory, deadline, and placement. The token charge of an action and a composed plan are

\begin{equation}
K_t(x)=\sum_{r\in\mathcal{R}_{\mathrm{phys}}}p_{r,t}\widehat d_t^r(x)
\label{eq:plan_token_charge}
\end{equation}
\begin{equation}
K_t(P)=\sum_{r\in\mathcal{R}_{\mathrm{phys}}}p_{r,t}\widehat d_t^r(P)
\end{equation}
where $p_{r,t}$ is the current per-unit shadow price. The aggregation operator is resource-specific: transmitted bytes add across actions, while peak memory depends on overlap and tensor lifetime. After execution, the runtime reconciles reserved demand $D_t^r$ with realized demand $\widetilde D_t^r$:
\begin{equation}
D_t^{r,\mathrm{rec}}=D_t^r-[D_t^r-\widetilde D_t^r]_+ +[\widetilde D_t^r-D_t^r]_+
\label{eq:demand_reconciliation}
\end{equation}
Prices are then updated from the reconciled demand $D_t^{r,\mathrm{rec}}$:
\begin{equation}
p_{r,t+1}=\min\{p_r^{\max}[p_{r,t}+\eta_t(D_t^{r,\mathrm{rec}}-A_t^r)]_+\}
\label{eq:price_update}
\end{equation}
Under a convex relaxation this is a projected dual update; the integer plan selector makes no general convergence claim. The token bank reserves predicted demand, refunds unused reservations. When realized demand exceeds the reservation, the runtime charges the excess to the token balance.

\subsection{Plan Selection and Module Integration}

After compatibility and feasibility filtering, TradeFL makes one system-level decision:
\begin{equation}
P_t^*=\arg\max_{P\in\mathcal{P}_t}\underbrace{[\widehat U_t(P)-K_t(P)]}_{G_t(P)}
\label{eq:unified_objective}
\end{equation}
subject to
\begin{equation}
\widehat d_t^r(P)\le A_t^r\quad\forall r\in\mathcal{R}_{\mathrm{phys}},\qquad P\models\mathcal{H}_t
\end{equation}
Here $\mathcal{P}_t$ contains mutually compatible plans, $\widehat U_t(P)$ includes predicted quality and timeliness, and $K_t(P)$ is the token charge. Incompatibilities are represented by exclusion from $\mathcal{P}_t$ rather than by a soft penalty. If the feasible set is empty, the runtime reports the violated requirements and invokes the deployment fallback policy.
Lightweight wrappers convert each optimizer’s output into TradeFL’s common action format. A client selector provides a participant-set capability; an adaptation module provides model and quality metadata; a memory manager provides a tensor-placement proposal; and a partitioner provides an execution path and infrastructure requirements. Since each adapter reports dependencies and exclusions, modules can remain independently developed while the runtime checks whether their outputs describe one executable plan.
For each decision, the audit record stores the state snapshot, action versions, dependency checks, hard-constraint results, shadow prices, predicted demands, selected plan, and highest-ranked rejected alternatives. After execution, realized demand and utility are appended to the same record. The record makes clear whether a plan lost because it was incompatible, infeasible, less useful, or more expensive under current scarcity.

\subsection{Profile-Based Plan Characterization}
In addition to the dynamic scheduler of Equation 11, we use a static score to characterize completed model-plan profiles. This score is used for profile-level comparison and plan selection; it is distinct from the
dynamic shadow-price objective used in scheduler replay and online training.
For each completed plan $P$, the implementation replaces predicted quantities with measured profile values.
Let $\mathcal K$ denote the enabled evaluation metrics. Each metric $k\in\mathcal K$ has a positive
normalization scale $b_k$ and a nonnegative weight $w_k$, with

\begin{equation}
\sum_{k\in\mathcal K}w_k=1
\end{equation}

The normalized cost is
$\bar d_k(P)=\frac{d_k(P)}{b_k}$.

The evaluated metrics are peak memory, compute time, communication volume, energy, latency, privacy risk, and
accuracy loss, although individual metrics may be disabled when no reliable measurement is available. When
metrics are disabled, the implementation assigns them zero weight and renormalizes the remaining weights.
We define accuracy loss relative to a configured reference accuracy $A_{\mathrm{ref}}$:

\begin{equation}
  \Delta A(P)=\max\left\{0,\,
  A_{\mathrm{ref}}-A_{\mathrm{val}}(P)\right\}
\end{equation}

The static profile score is

  \begin{equation}
  J_{\mathrm{profile}}(P)=
  \sum_{k\in\mathcal K\setminus\{\mathrm{acc}\}}
  w_k\frac{d_k(P)}{b_k}
  +
  w_{\mathrm{acc}}
  \frac{\Delta A(P)}{b_{\mathrm{acc}}}
  \end{equation}

The profile selector first applies the configured hard constraints and then chooses

\begin{equation}
P^*=\arg\min_{P\in\mathcal P_{\mathrm{feas}}}
J_{\mathrm{profile}}(P)
\end{equation}

The normalization scales in this objective are used to compare heterogeneous measurements. Hard feasibility is evaluated separately using the configured memory
capacity, round-latency deadline, time-to-target limit, minimum validation accuracy, and target
attainment requirement.

\section{Implementation}
\label{sec:implementation}

\subsection{Scheduling Pipeline}
\label{sec:pipeline}

Figure~\ref{fig:TradeFL_architecture} summarizes the implementation pipeline. The runtime loads deployment policy and observed state, collects module actions through the common interface, resolves capabilities and exclusions, and constructs compatible plans. It rejects hard violations before applying RT prices, ranks the remaining plans, and records both the selection and rejected alternatives. Execution measurements reconcile predicted and realized demand, update shadow prices, and trigger reselection when resource availability, workload, policy, or model state changes materially.
This pipeline gives every module a common interface and preserves both estimated and realized cost in the audit trail. The current prototype enumerates the compatible configured plan set exactly: with $N=|\mathcal{P}_t|$ composed plans, $m=|\mathcal{R}_{\mathrm{phys}}|$ resources, and at most $a$ constituent actions per plan, compatibility checking, filtering, and scoring cost $O(N(m+a))$ time and $O(Nm)$ storage after plan generation. Our plan-level evaluation contains seven configurations: six federated plans and one centralized baseline. We separately measure decision overhead and compare TradeFL with greedy, independent, static weighted-sum, and oracle policies.

\begin{algorithm}[!t]
\caption{TradeFL plan scheduling}
\label{alg:TradeFL}
\begin{algorithmic}[1]
\REQUIRE State $z_t$, actions $\mathcal{X}_t$, hard requirements $\mathcal{H}_t$, prices $\mathbf p_t$
\ENSURE Selected plan $P_t^*$ and audit record $\mathcal{L}_t$
\STATE $\mathcal{P}_t\gets\textsc{Compose}(\mathcal{X}_t)$; $\mathcal{F}_t\gets\emptyset$
\FOR{each $P\in\mathcal{P}_t$}
  \STATE Predict $\widehat{\mathbf d}_t(P)$ and $\widehat U_t(P)$
  \IF{$P$ fails compatibility, capacity, or $\mathcal{H}_t$}
    \STATE Record the failed checks in $\mathcal{L}_t$
  \ELSE
    \STATE $G_t(P)\gets\widehat U_t(P)-\sum_r p_{r,t}\widehat d_t^r(P)$
    \STATE $\mathcal{F}_t\gets\mathcal{F}_t\cup\{(P,G_t(P))\}$
  \ENDIF
\ENDFOR
\IF{$\mathcal{F}_t=\emptyset$}
  \RETURN deployment fallback and $\mathcal{L}_t$
\ENDIF
\STATE $P_t^*\gets\arg\max_{(P,G)\in\mathcal{F}_t}G$; reserve $\widehat{\mathbf d}_t(P_t^*)$
\STATE Execute $P_t^*$; measure $\widetilde{\mathbf D}_t$ and $U_t^{\mathrm{real}}$
\STATE Reconcile demand by Equation~\ref{eq:demand_reconciliation}
\STATE Update $\mathbf p_{t+1}$ by Equation~\ref{eq:price_update}; append outcome to $\mathcal{L}_t$
\RETURN $P_t^*,\mathcal{L}_t$
\end{algorithmic}
\end{algorithm}

\subsection{Runtime Components}

A TradeFL runtime consists of six logical components. The \emph{module registry and adapters} expose specialized optimizers through the common action interface. The \emph{composition engine} resolves provided and required capabilities, dependencies, and mutual exclusions. The \emph{feasibility checker} enforces capacity, quality, infrastructure, and deployment-policy constraints before ranking. The \emph{monitor and profiler} record availability, network quality, battery state, memory pressure, model state, deadlines, and predicted or realized action demands. The \emph{token bank and pricer} normalize physical quantities, reserve budgets, apply shadow prices, and reconcile transactions. Finally, the \emph{selector and audit logger} rank feasible plans, choose the plan for the next round, and retain the evidence needed to explain or reproduce that choice.

For federated training, each client action specifies local epochs, batch size, update compression, expected upload size, and the participant-set capability it requires. For edge inference, each action specifies whether execution is local, split, or cloud-assisted and declares its placement and connectivity dependencies. For SLM adaptation, actions may include LoRA rank, updated layers, context length, cache reuse, and quantization. A high-rank update consumes memory and energy tokens; split inference consumes bandwidth tokens; and a low-latency path may consume extra compute tokens. When measurements diverge from predictions or availability changes, the runtime updates the relevant prices and repeats composition, feasibility checking, and selection rather than allowing individual modules to adapt in isolation.
The implementation uses two explicit configuration layers. The federation controller defines client sampling, profiling, convergence, and feasibility settings, while the model runtime defines micro-batching, precision, and model-specific adaptation.

\begin{table*}[!t]
\centering
\caption{Controller and profiler settings.}
\label{tab:federation_config}
\small
\resizebox{\textwidth}{!}{%
\begin{tabular}{llll}
\toprule
\rowcolor{nsdigray}\textbf{Category} & \textbf{Parameter} & \textbf{Configured value} & \textbf{Role in TradeFL} \\
\midrule
Federation & Clients / sampling ratio & 5 / 0.6 & three of five clients are sampled per round \\
Local workload & Local epochs / controller batch / sequence length & 3 / 4 / 128 & common local workload for each selected client \\
Profiling & Profiling rounds / repetitions / seeds & 3 / 3 / \{42,43,44\} & repeated resource and utility measurement \\
Aggregation & Aggregation rule & FedAvg & common server update across plans \\
Convergence & Target quality / maximum rounds & 0.70 / 20 & scheduler-replay attainment target and maximum federation-round budget \\
Reference & Reference utility / primary metric & 0.90 / accuracy & defines normalized accuracy loss \\
Dataset & Dataset and splits & PubMedQA; train, validation, and test JSONL & common data source for every plan \\
\bottomrule
\end{tabular}%
}
\end{table*}

\begin{table*}[!t]
\centering
\caption{Shared training settings for the six federated plans.}
\label{tab:training_config}
\small
\resizebox{\textwidth}{!}{%
\begin{tabular}{llll}
\toprule
\rowcolor{nsdigray}\textbf{Parameter} & \textbf{Configured value} & \textbf{Parameter} & \textbf{Configured value} \\
\midrule
Micro-batch size & 1 & Gradient accumulation steps & 8 \\
Learning rate & $2\times10^{-4}$ & Maximum sequence length & 512 \\
BF16 enabled & true & FP16 enabled & false \\
Compute dtype & \texttt{bfloat16} & CPU override (\texttt{use\_cpu}) & null \\
GPU memory model & host-backed shared memory; no separate VRAM total reported & Host RAM & 119 GiB total; 115 GiB available \\
\bottomrule
\end{tabular}%
}
\end{table*}

\subsection{Integrating Configured Federated Plans}

Table~\ref{tab:configured_models} lists the six federated experiments and the measured centralized Qwen2.5-7B baseline. The centralized baseline provides a no-federation reference with zero communication, but it differs from the federated plans in both execution mode and, for most comparisons, model backbone.
Table~\ref{tab:constraint_config} reports the hard feasibility settings and how TradeFL applies them. The scheduler replay uses a target quality of 0.70 for target-attainment reporting, while the minimum validation utility remains 0.40 as the hard admissibility threshold.

\begin{table*}[!t]
\centering
\caption{Evaluated plans and the centralized reference.}
\label{tab:configured_models}
\small
\begin{tabular}{lllll}
\toprule
\rowcolor{nsdigray}\textbf{Experiment ID} & \textbf{Model} & \textbf{Architecture} & \textbf{Method configuration}  \\
\midrule
LLaMA QLoRA & Llama-3-8B & FedAvg & QLoRA, $r=8$, $\alpha=16$ \\
LLaMA LoRA & Llama-3-8B & FedAvg & LoRA, $r=8$, $\alpha=16$ \\
DeepSeek LoRA & DeepSeek-R1-8B & FedAvg & LoRA, $r=8$, $\alpha=16$ \\
Bio BERT base & Bio\_ClinicalBERT & FedAvg & Full fine-tuning \\
Bio BERT SplitFed & Bio\_ClinicalBERT & FedAvg & Split layer 6 \\
Bio BERT distill & Bio\_ClinicalBERT & FedAvg & Distill., $T=2$, $\alpha=0.5$ \\
\rowcolor{nsdiorange}Qwen central & Qwen2.5-7B & Centralized & No aggregation \\
\bottomrule
\end{tabular}%
\end{table*}

\begin{table*}[t]
\centering
\caption{Hard constraints and scheduler handling.}
\label{tab:constraint_config}
\footnotesize
\resizebox{\textwidth}{!}{%
\begin{tabular}{llll}
\toprule
\rowcolor{nsdigray}\textbf{Constraint} & \textbf{Configured value} & \textbf{Unit} & \textbf{TradeFL handling} \\
\midrule
Client memory capacity & 8,589,934,592 & bytes (8 GiB) & reject a plan whose mandatory-client peak exceeds capacity \\
Maximum round latency & 120 & seconds & reject a round plan exceeding the deadline \\
Maximum time-to-target & 28,800 & seconds (8 h) & reject a plan that cannot reach target within the budget \\
Minimum validation utility & 0.40 & accuracy & reject a plan below the required quality \\
Hospital edge required & false & Boolean & edge execution is optional, not guaranteed \\
Public cloud allowed & false & Boolean & remove public-cloud plans before weighted scoring \\
\bottomrule
\end{tabular}%
}
\end{table*}

\section{Evaluation Methodology}
\label{sec:evaluation}

\subsection{Candidate Plans and Controlled Protocol}

  \paragraph{Infrastructure.}
  We execute the complete federated training and online scheduling loop on a
  single NVIDIA GB10 system, with the aggregation process and all client
  computations colocated on the same host. The experiment instantiates
  logical clients over disjoint training-data partitions. The selected clients execute their local
  training sequentially on the shared accelerator, after which their updates are
  combined using sample-weighted FedAvg. Thus, the experiment exercises actual
  client partitioning, client selection, local Transformer training, and model
  aggregation. Different policies can select different client subsets and consequently produce different training trajectories, resource
  measurements, and validation and test outcomes. Table~\ref{tab:infrastructure}
  summarizes the implementation and measurement boundary.

  For each client update, compute time is measured around the local
  \texttt{Trainer.train()} execution. Round latency is measured separately from
  the beginning of sequential client execution through aggregation and
  centralized validation and test evaluation. Scheduler decision overhead is
  timed independently and is therefore not included in the reported round
  latency.
  Peak accelerator memory is obtained from
  \texttt{torch.cuda.max\_memory\_allocated()} after resetting PyTorch's peak
  memory statistics before each local training operation. The reported
  round-level value is the maximum observed among the selected clients, and the
  run-level value is the maximum across completed rounds. On the GB10 platform,
  this measures PyTorch accelerator allocations backed by the platform's unified
  memory architecture; it should not be interpreted as total system-memory use
  or independently provisioned memory for each logical client.
  Energy is estimated by sampling the aggregate power draw reported by
  \texttt{nvidia-smi} every $0.5$ seconds and applying trapezoidal integration
  over wall-clock time. The resulting value is total visible-GPU board energy
  during the measured interval. The implementation does not subtract an idle
  power baseline and does not measure CPU, DRAM, networking, or complete
  facility-level energy. When NVIDIA power telemetry is unavailable, the
  implementation reports the energy value as missing rather than substituting a
  modeled estimate.
  Communication volume is computed from the in-memory sizes of tensors or NumPy
  arrays associated with logical federated transfers. For conventional
  federated plans, this includes downloading the current trainable global state
  to each selected client and uploading that client's trainable update. For
  SplitFed, the accounting additionally includes activation tensors crossing the
  configured Transformer cut and their corresponding backward gradients. These
  quantities represent application-level tensor payload bytes.

\begin{table}[!t]
\centering
\caption{Controlled testbed and measurement scope.}
\label{tab:infrastructure}
\scriptsize
\setlength{\tabcolsep}{3pt}
\begin{tabular}{@{}p{0.22\columnwidth}p{0.76\columnwidth}@{}}
\toprule
\rowcolor{nsdigray}\textbf{Dimension} & \textbf{Implementation and measurement scope} \\
\midrule
Execution & One NVIDIA GB10 host runs aggregation and all clients; selected clients train sequentially, updates merged by sample-weighted FedAvg. \\
Compute / latency & Compute: wall-clock around each client's \texttt{Trainer.train()}, summed per round. Latency: sequential training + aggregation + evaluation; excludes scheduler time. \\
Scheduling overhead & Client-subset selection time from a nanosecond counter; reported separately in $\mu$s. \\
Memory & PyTorch \texttt{max\_memory\_allocated()} after reset, maximum over clients and rounds; peak allocation on unified memory, not host total. \\
Energy & \texttt{nvidia-smi} board power sampled at 0.5~s, trapezoidal integration; idle power not subtracted. \\
Communication & Payload bytes of global-state download and client-update upload; SplitFed adds cut-layer activations and gradients. No transport, headers, or retransmissions. \\
Network & No bandwidth, RTT, congestion, or loss model; outside scope. \\
\bottomrule
\end{tabular}
\end{table}

\paragraph{Dataset.}
We evaluate TradeFL on PubMedQA~\cite{jin2019pubmedqa}, a biomedical question-answering dataset constructed from PubMed research articles. Each example comprises a research question, its associated abstract context, and a categorical answer from {\texttt{yes}, \texttt{no}, \texttt{maybe}}. Correct prediction therefore requires interpreting the evidence and conclusion in the accompanying abstract rather than relying solely on general-domain knowledge. We use the expert-labeled PQA-L subset of \(1{,}000\) examples and apply a deterministic shuffle with seed \(42\), followed by an \(80/10/10\) split into \(800\) training, \(100\) validation, and \(100\) test examples. Across all model families, we concatenate the abstract sections into a common textual context, pair the context with the research question, and constrain the output to exactly one of the three labels. For the online baseline study, we instead construct explicitly non-IID clients using a label-based Dirichlet partition with \(\alpha=0.5\). We report these results separately in Section~\ref{sec:baseline_comparison} to avoid conflating the two partitioning protocols.

\paragraph{Model and plan configurations.}
We characterize seven configurations: three LLaMA/DeepSeek-8B adaptation plans, three Bio\_ClinicalBERT plans, and one centralized Qwen2.5-7B reference (Table~\ref{tab:configured_models}). Same-backbone comparisons isolate the effects of adaptation and execution-plan choices, whereas the centralized configuration provides a zero-federation-communication reference point. Based on these configurations, we organize the evaluation around three questions: (1) how different plans trade off resources and utility, (2) how scheduling policies behave under the measured resource profiles, and (3) how TradeFL compares with online client-selection baselines. Table~\ref{tab:heterogeneity} summarizes the controlled sources of heterogeneity exercised by each evaluation component. Together, these dimensions clarify which forms of heterogeneity each experiment evaluates and which remain outside its scope.


\begin{table}[!t]
\centering
\caption{Heterogeneity dimensions covered by the evaluation.}
\label{tab:heterogeneity}
\scriptsize
\begin{tabular}{@{}p{0.16\columnwidth}p{0.47\columnwidth}p{0.25\columnwidth}@{}}
\toprule
\rowcolor{nsdigray}\textbf{Dimension} & \textbf{Controlled variation} & \textbf{Evaluated in} \\
\midrule
\rowcolor{nsdiblue!10}\textbf{Statistical} & Seeded IID splits; Dirichlet label skew ($\alpha=0.5$) & Replay; online baselines \\
\rowcolor{nsditeal!10}\textbf{Model/plan} & Three backbones; LoRA, QLoRA, full tuning, SplitFed, and distillation & Plan profiling \\
\rowcolor{nsdigreen!10}\textbf{Resource} & Measured memory, compute, traffic, latency, and energy & Feasibility; ranking \\
\rowcolor{nsdiorange!10}\textbf{Temporal} & Predicted and realized demand; prices over three decision epochs & Fixed vs. dynamic \\
\rowcolor{nsdigray!45}\textbf{Scale} & Three-of-five selection; full participation at 10 and 50 clients & Replay; scalability \\
\bottomrule
\end{tabular}
\end{table}



\subsection{Measurement and Instrumentation}

We use the protocol in Table~\ref{tab:measurement_protocol}. Compute excludes network waiting, communication sums transmitted bytes, integrated visible-GPU board energy, and memory records peak allocation after warm-up. We distinguish mean round latency, which is checked against the round deadline, from elapsed run latency. When a run does not reach the target, its elapsed time is a censored observation horizon rather than a time-to-target measurement.

\begin{table*}[!t]
\centering
\caption{Plan-level measurement protocol.}
\label{tab:measurement_protocol}
\footnotesize
\begin{tabular}{p{0.12\textwidth}p{0.32\textwidth}p{0.18\textwidth}p{0.28\textwidth}}
\toprule
\rowcolor{nsdigray}\textbf{Item} & \textbf{Primary measurement} & \textbf{Unit} & \textbf{System aggregation} \\
\midrule
Memory & Peak allocation after warm-up & Ratio & Maximum across mandatory clients \\
Compute & Device time to target; FLOPs optional & s or accelerator-h & Weighted sum plus straggler \\
Communication & Upload/download payload bytes & MB or GB & Sum across links and rounds \\
Energy & integrated visible-GPU board energy & J or Wh & Client + edge + server \\
Latency & End-to-end time to target & s or h & Wall-clock completion \\
Accuracy loss & Gap from common reference utility & Ratio or points & Global and worst-client \\
\bottomrule
\end{tabular}
\end{table*}

\subsection{Selection and Reporting}

The workflow generates candidates, filters infeasible plans, profiles representative steps, and normalizes utility and cost. We report utility, feasibility, memory, compute, communication, latency, and energy. Online scheduler evidence comes from training five policies in Table~\ref{tab:scheduler_definitions} over three seeds. Each treatment selects three of five clients per round from
\(\mathcal{X}=\{S\subseteq\{1,\ldots,5\}:|S|=3\}\), which contains
\(\binom{5}{3}=10\) candidate subsets. The clients correspond to deterministic IID partitions of the training dataset rather than distinct devices; consequently, selecting a different subset changes the examples contributing to the local updates and may also change the observed computation time, peak memory, and communication demand. Greedy scheduling selects the subset with the greatest predicted utility, currently approximated by the combined number of local training examples; independent/per-resource scheduling minimizes the largest demand-to-availability ratio; and static weighted-sum scheduling minimizes the sum of normalized resource demands. Dynamic-price TradeFL uses the current prices \(p_{r,t}\) and, after executing the selected subset, reconciles predicted and realized demands and applies the projected update
in Equation~\ref{eq:price_update}.
Repeated pressure on a scarce resource can therefore increase its price and alter the ranking of client subsets in subsequent rounds, whereas static policies cannot adapt their relative resource penalties. The clients are therefore IID partitions, and memory and communication demands are often similar across subsets. The non-IID online batch in section~\ref{sec:baseline_comparison} uses a Dirichlet label partition ($\alpha=0.5$), distinct from the earlier IID characterization.

Offline scheduler replay instead ranks completed model-plan records and reports the selected records' measured outcomes without executing new training. Table~\ref{tab:scheduler_results} reports replay and online summaries in separate blocks; only its online block pools the six model/adaptation configurations. Table~\ref{tab:online_baseline_comparison} retains separate model-by-scheduler results and averages only across the three seeds within a treatment. Run totals, mean round latency, target attainment, and decision overhead are reported according to their distinct meanings; no online oracle outcome is inferred from replay.

\begin{table}[!t]
\centering
\caption{Scheduler treatments.}
\label{tab:scheduler_definitions}
\scriptsize
\begin{tabular}{@{}>{\raggedright\arraybackslash}p{0.15\textwidth}p{\dimexpr0.3\textwidth-2\tabcolsep\relax}@{}}
\toprule
\rowcolor{nsdigray}\textbf{Scheduler} & \textbf{Implemented decision rule} \\
\midrule
\rowcolor{nsdigreen}TradeFL-dynamic & Feasibility filter + RT score; reconcile demand and update prices. \\
\hline
Independent/per-resource & Minimize $\max_r\widehat d_t^r/A_t^r$. \\
\hline
Static weighted-sum & Minimize $\sum_r\widehat d_t^r/A_t^r$ without hard filtering. \\
\hline
\rowcolor{nsdiorange}Greedy & Maximize current validation utility. \\
\hline
Oracle & Offline enumeration; prioritize target, test utility, then latency. \\
\bottomrule
\end{tabular}
\end{table}

\section{Plan Characterization and Scheduler Replay}
\label{sec:plan_results}

The first part of this section reports workload-level differences among QLoRA, LoRA, SplitFed, federated distillation, full fine-tuning, and the centralized Qwen baseline. These figures explain the candidate costs supplied to the replay, but the scheduler comparison follows in Section~\ref{sec:scheduler_results}.

\subsection{Utility and Feasibility}

\begin{figure*}[!t]
\centering
\includegraphics[width=0.32\textwidth]{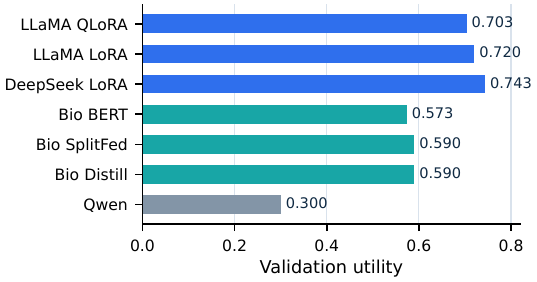}
\includegraphics[width=0.32\textwidth]{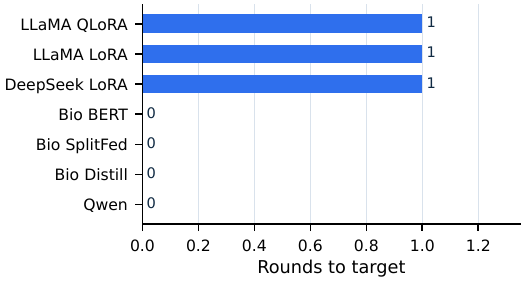}
\includegraphics[width=0.32\textwidth]{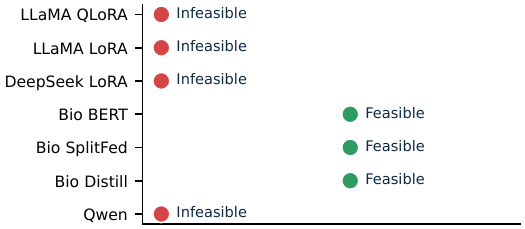}
\caption{Validation utility, rounds to the 0.70 target, and feasibility for seven completed model-plan runs. The federated 8B plans record one round to target but are infeasible under the full constraint set; the Bio\_ClinicalBERT plans are feasible but have no recorded target-attainment round.}
\label{fig:plan_overall}
\end{figure*}

\begin{figure*}[!t]
\centering
\includegraphics[width=0.24\textwidth]{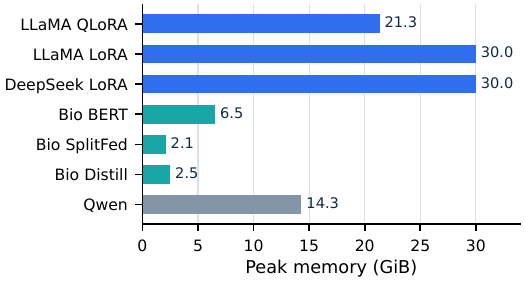}
\includegraphics[width=0.24\textwidth]{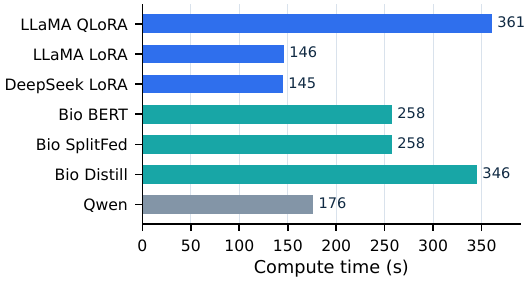}
\includegraphics[width=0.24\textwidth]{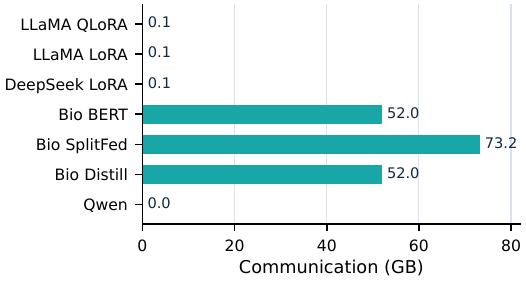}
\includegraphics[width=0.24\textwidth]{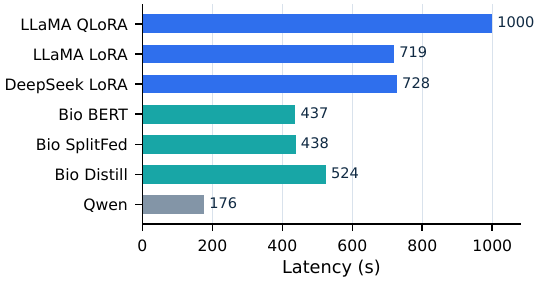}
\caption{Measured mean peak memory, compute time, communication, and latency for the seven completed model-plan runs, including the centralized Qwen baseline.}
\label{fig:plan_resources}
\end{figure*}

Figure~\ref{fig:plan_overall} separates utility, target progress, and feasibility. DeepSeek LoRA has the highest validation utility (0.7433), followed by LLaMA LoRA (0.7200); Qwen is lowest (0.3000). The 8B plans reach the 0.70 target in one round but fail the configured resource limits, whereas all Bio\_ClinicalBERT plans pass the 0.40 feasibility floor. Utility and admissibility are distinct axes.
Figure~\ref{fig:plan_resources} exposes the main cost trade-offs. QLoRA saves 28.9\% memory within the 8B group but costs 360.9 s compute, 999.6 s latency, and 33.49 kJ. SplitFed minimizes Bio\_ClinicalBERT memory (2.25 GB) while increasing communication to 73.2 GB. Distillation keeps baseline communication (52.0 GB) with 2.68 GB memory, at higher compute and energy. Qwen has zero federated communication and the shortest latency, but its utility is 0.30 and it is infeasible.
As reported in Table~\ref{tab:model_raw_values}, the federated 8B runs use 21,857--30,724 MiB and consume 19.0--33.5 kJ; all three are marked infeasible. The Bio\_ClinicalBERT plans use 2,144--6,699 MiB and 14.6--21.9 kJ and are marked feasible. Qwen uses 14,655 MiB and 4.53 kJ, but its validation utility is 0.30 and it is marked infeasible.

\begin{table*}[!t]
\centering
\caption{Mean results for the seven completed plans.}
\label{tab:model_raw_values}
\small
\resizebox{\textwidth}{!}{%
\begin{tabular}{lrrrrrrrrc}
\toprule
\rowcolor{nsdigray}\textbf{Plan} & \textbf{Val.} & \textbf{Test} & \textbf{Memory (MiB)} & \textbf{Comm. (MiB)} & \textbf{Compute (s)} & \textbf{Latency (s)} & \textbf{Energy (J)} & \textbf{Rounds} & \textbf{Feasible} \\
\midrule
LLaMA-3-8B QLoRA & 0.7033 & 0.6867 & 21,857 & 78 & 360.9 & 999.6 & 33,489 & 1 & No \\
LLaMA-3-8B LoRA & 0.7200 & 0.7200 & 30,724 & 78 & 146.3 & 719.3 & 19,061 & 1 & No \\
DeepSeek-R1-Distill LoRA & 0.7433 & 0.6633 & 30,724 & 78 & 145.2 & 727.6 & 19,046 & 1 & No \\
\rowcolor{nsdigreen}Bio\_ClinicalBERT baseline & 0.5733 & 0.4733 & 6,699 & 49,582 & 257.8 & 437.3 & 14,617 & -- & Yes \\
\rowcolor{nsditeal}Bio\_ClinicalBERT SplitFed & 0.5900 & 0.4900 & 2,144 & 69,839 & 257.7 & 438.1 & 14,653 & -- & Yes \\
Bio\_ClinicalBERT federated distillation & 0.5900 & 0.4900 & 2,560 & 49,582 & 345.6 & 524.2 & 21,881 & -- & Yes \\
\rowcolor{nsdiorange}Qwen2.5-7B centralized & 0.3000 & 0.2700 & 14,655 & 0 & 176.5 & 176.5 & 4,526 & -- & No \\
\bottomrule
\end{tabular}%
}
\end{table*}

\subsection{Pareto Views}

\begin{figure*}[!t]
\centering
\includegraphics[width=0.33\textwidth]{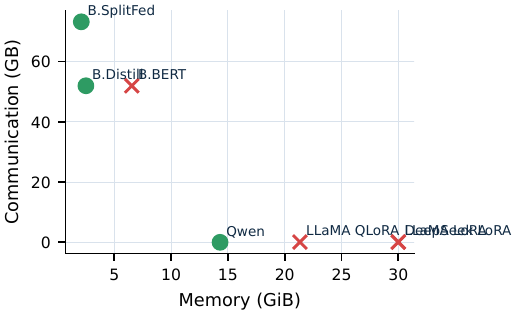}
\includegraphics[width=0.33\textwidth]{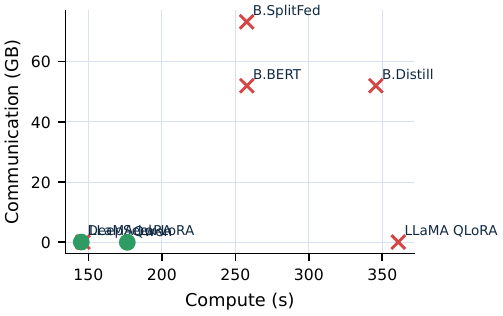}
\includegraphics[width=0.33\textwidth]{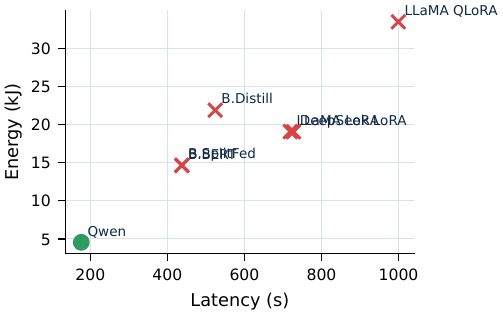}
\caption{Pareto views for memory versus communication (left), compute time versus communication (middle), and latency versus measured energy (right). Green circles are nondominated within the supplied mean values; red crosses are dominated. Cost-only Pareto status does not imply feasibility or sufficient utility.}
\label{fig:pareto_resources}
\end{figure*}

Figure~\ref{fig:pareto_resources} shows pairwise Pareto status, where a plan is dominated when another observed plan is no worse on both displayed costs and strictly better on at least one. In the memory--communication view, Qwen, Bio\_ClinicalBERT SplitFed, and Bio\_ClinicalBERT federated distillation lie on the frontier. Qwen dominates all three federated 8B plans because it uses less memory and no communication; federated distillation dominates the Bio\_ClinicalBERT baseline by using less memory at the same communication volume. In the compute--communication view, Qwen and DeepSeek LoRA are nondominated: Qwen minimizes communication, while DeepSeek offers lower compute time than the other federated plans. Qwen is the sole nondominated point for latency versus energy. These cost-only frontiers must be read together with utility and feasibility because Qwen has the lowest validation utility and is marked infeasible.

\subsection{Scheduler Replay and Online Outcomes}
\label{sec:scheduler_results}

Table~\ref{tab:scheduler_results} combines the scheduler replay and the separately executed online experiment in one table, with the two protocols explicitly separated.

\begin{table*}[!t]
\centering
\caption{Scheduler replay and online training reported separately in one table. Replay values retain the three-seed comparison over completed model-plan records. Online values are the exported means across six model/adaptation configurations within each seed and then across seeds 42--44 (18 runs per measured scheduler); they are not per-model results.}
\label{tab:scheduler_results}
\small
\resizebox{\textwidth}{!}{%
\begin{tabular}{@{}lrrrrrrrrrr@{}}
\toprule
\rowcolor{nsdigray}\textbf{Scheduler} & \textbf{Test utility} & \textbf{Deadline viol.} & \textbf{Memory viol.} & \textbf{Comm. (GB)} & \textbf{Energy (kJ)} & \textbf{Attained (s)} & \textbf{Horizon (s)} & \textbf{Censor} & \textbf{Attain} & \textbf{Overhead ($\mu$s)} \\
\midrule
\multicolumn{11}{l}{\textbf{Offline scheduler replay}} \\
\rowcolor{nsdiorange}Greedy & 0.697 & 1.000 & 1.000 & 0.109 & 34.89 & 1,119.7 & -- & 0.000 & 1.000 & 69.6 \\
Independent/per-resource & 0.560 & 0.333 & 0.333 & 34.687 & 20.88 & 997.5 & 438.9 & 0.667 & 0.333 & 382.7 \\
Oracle (enumeration) & 0.490 & 0.000 & 0.000 & 59.018 & 14.57 & -- & 433.3 & 1.000 & 0.000 & 938.7 \\
Static weighted-sum & 0.547 & 1.000 & 1.000 & 0.055 & 14.02 & 706.4 & 176.5 & 0.333 & 0.667 & 425.9 \\
\rowcolor{nsdigreen}TradeFL & 0.490 & 0.000 & 0.000 & 59.018 & 14.57 & -- & 433.3 & 1.000 & 0.000 & 312.4 \\
\midrule
\multicolumn{11}{l}{\textbf{Online federated training}} \\
Greedy & 0.483 & 0.500 & 0.500 & 8.359 & 15.61 & 729.8 & 476.6 & 0.833 & 0.167 & 414.1 \\
Independent/per-resource & 0.470 & 0.500 & 0.500 & 10.183 & 17.66 & -- & 626.2 & 1.000 & 0.000 & 439.2 \\
Oracle (enumeration) & -- & -- & -- & -- & -- & -- & -- & -- & -- & -- \\
Static weighted-sum & 0.489 & 0.500 & 0.500 & 11.010 & 17.77 & -- & 631.8 & 1.000 & 0.000 & 439.8 \\
\rowcolor{nsdigreen}TradeFL & 0.511 & 0.500 & 0.500 & 8.627 & 15.73 & 729.6 & 481.3 & 0.833 & 0.167 & 442.0 \\
\bottomrule
\end{tabular}%
}
\end{table*}

\paragraph{Offline replay. }
Replay does not train clients. It receives completed records containing a plan identifier, validation and test utility, peak memory, mean round latency, communication, and energy. A replay scheduler selects an existing record, and that record's already-measured test utility and resource costs become the replay outcome. Selecting a Bio\_ClinicalBERT SplitFed record for seed 42, for example, does not rerun SplitFed or select clients $\{0,2,4\}$. Replay instead asks which previously measured record a ranking rule would select. Although the records originate from actual training, replay does not generate the counterfactual training trajectory that its own sequence of client selections would have produced. The two protocols therefore evaluate different decision objects and must not be interpreted as interchangeable experiments.

\paragraph{Online scheduling. }
During actual federated training, the model/adaptation configuration is fixed for the entire run, for example Bio\_ClinicalBERT with SplitFed under TradeFL. Before each round, the scheduler selects participating clients. With five clients and three participants, it enumerates $\binom{5}{3}=10$ candidate subsets, including $\{0,1,2\}$, $\{0,1,3\}$, and $\{2,3,4\}$. The selected clients actually train, and their updates change the global model and its next validation utility. Execution feedback informs subsequent client-utility estimates, resource-demand predictions, and scheduling decisions. Consequently, different client choices can change the training trajectory, completed-round count, final test utility, and accumulated energy and latency. The online experiment therefore asks which clients should train in the current round and what model outcome follows from those decisions.

Online Greedy selects the candidate client subset with the largest predicted utility, $\widehat U_t(S)=\sum_{i\in S}\widehat u_{i,t}$. Client utilities are initialized from label representativeness and subsequently updated using observed validation gain. If the selected subset is $\{0,2,4\}$, those clients train and their updates produce a new global model. Offline Greedy instead selects the completed plan record with the largest measured validation utility; it may select a LLaMA LoRA record without using per-client utilities or performing any new training. Thus, online Greedy maximizes predicted utility over client subsets, whereas replay Greedy maximizes measured validation utility over completed records. Their different reported test utilities are outcomes of these different selection problems, not repeated measurements of the same decision rule on the same action space.

\begin{figure*}[!t]
\centering
\includegraphics[width=0.24\textwidth]{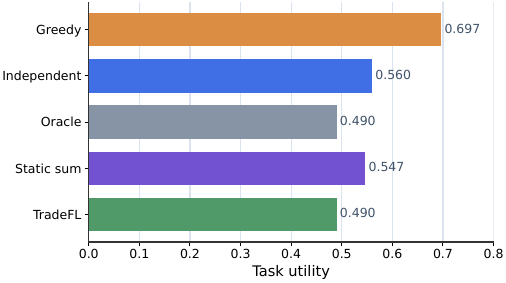}
\includegraphics[width=0.24\textwidth]{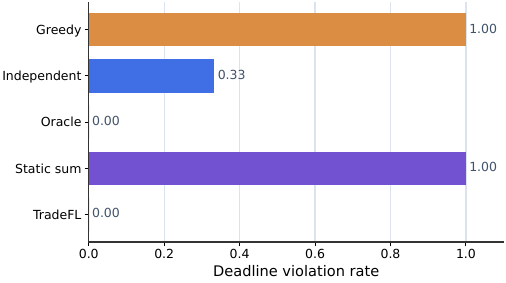}
\includegraphics[width=0.24\textwidth]{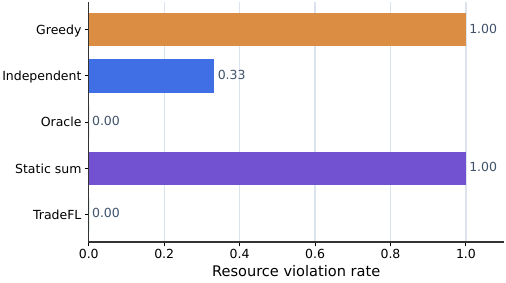}
\includegraphics[width=0.24\textwidth]{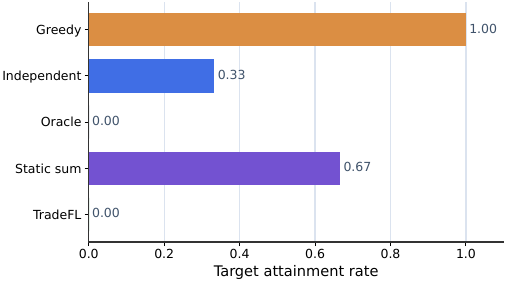}
\vspace{-1em}
\caption{Scheduler-replay utility, deadline/SLO violations, memory-resource violations, and target-attainment rate. Bars show means across three seeds. TradeFL and the oracle have zero observed violations but do not attain the target; greedy attains the target in every seed but violates both constraints in every seed.}
\label{fig:scheduler_outcomes}
\end{figure*}

\begin{figure*}[!t]
\centering
\includegraphics[width=0.24\textwidth]{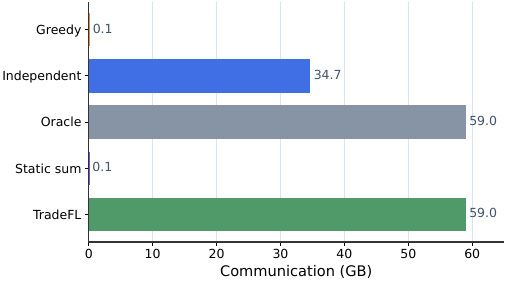}
\includegraphics[width=0.24\textwidth]{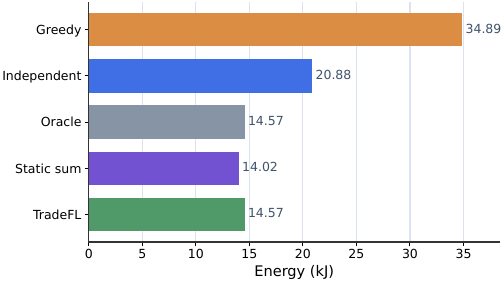}
\includegraphics[width=0.24\textwidth]{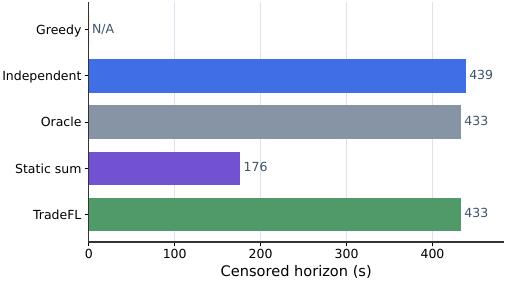}
\includegraphics[width=0.24\textwidth]{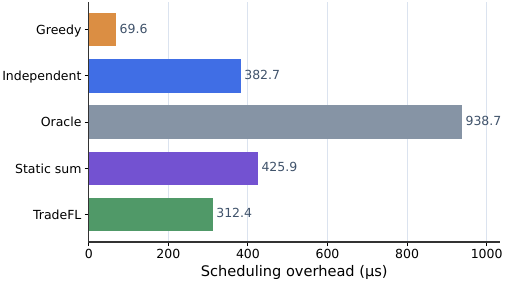}
\vspace{-1em}
\caption{Scheduler-replay communication, energy, censored observation horizon, and scheduling overhead. The horizon is defined only for nonattaining seeds. Bars show means across three seeds.}
\vspace{-1em}
\label{fig:scheduler_costs}
\end{figure*}

In the scheduler replay, Figure~\ref{fig:scheduler_outcomes}, Greedy has test utility 0.697 but violates both reported resource limits in every seed; TradeFL has utility 0.490, zero observed violations, and no target attainment. Relative to independent per-resource scheduling, TradeFL selects profiles with 30.2\% lower energy and 70.1\% higher communication, as shown in Figure~\ref{fig:scheduler_costs} . The 312.4~$\mu$s overhead measures replay selection work, not online training. Agreement with the replay oracle's aggregate outcomes does not establish general online optimality.

In the online block, TradeFL has mean test utility 0.511, compared with 0.483 for Greedy, 0.470 for independent/per-resource scheduling, and 0.489 for static weighted-sum. TradeFL's reported energy and communication are 15.73~kJ and 8.627~GB, below independent scheduling's 17.66~kJ and 10.183~GB, but above Greedy's 15.61~kJ and 8.359~GB. These are averages across the measured configurations, not uniform per-model improvements. The underlying runs also have different stopping outcomes: TradeFL completes 4.28 rounds on average, versus 5.00 for independent scheduling, so lower total costs are not equal-work efficiency estimates.

All four measured online schedulers have deadline and memory violation rates of 0.500 in the combined summary. Each has violations on the three 8B configurations and none on the three Bio\_ClinicalBERT configurations. The deadline statistic is the fraction of runs whose mean round latency exceeds the recorded limit, not the fraction of individual rounds missing deadlines. TradeFL and Greedy attain the target in 0.167 of the online runs, while independent and static weighted-sum do not attain it; TradeFL's mean measured decision overhead is 442.0~$\mu$s, versus 414.1--439.8~$\mu$s for the other three measured methods.

\subsection{Online Baseline Comparison}
\label{sec:baseline_comparison}

We compare TradeFL with FedCS~\cite{nishio2019fedcs}, Oort~\cite{lai2021oort}, and PEDPC~\cite{ji2022pedpc} in separately executed online training runs. Every scheduler is evaluated with seeds 42--44 under each of the six federated model configurations, yielding 24 treatments and 72 runs. The model and adaptation method remain fixed within a run; the scheduler controls client participation under the Dirichlet partition described above.
TradeFL matches the highest mean test utility in five of the six model configurations; on LLaMA QLoRA it trails PEDPC by 0.007. For the three Bio\_ClinicalBERT configurations, TradeFL preserves the 0.490 utility achieved by FedCS and Oort while completing fewer rounds and using less energy. PEDPC often completes fewer rounds and consumes less energy, but its test utility is 0.03--0.06 lower on these workloads. Because completed rounds vary across schedulers, the reported totals describe each observed training horizon and do not form an equal-work comparison. Across all policies, the 8B configurations exceed the 8~GiB memory limit, whereas the Bio\_ClinicalBERT configurations remain within it; target attainment and resource compliance remain separate outcomes.

\begin{table}[!t]
\centering
\caption{Online scheduler comparison. Each row is the mean of three runs. Rds.\ means completed rounds; Mem.\ is mean run-level peak client allocation. Lat.\ is exported run/target latency, not mean round latency.}
\label{tab:online_baseline_comparison}
\scriptsize
\setlength{\tabcolsep}{2.5pt}
\renewcommand{\arraystretch}{0.9}
\resizebox{\columnwidth}{!}{%
\begin{tabular}{@{}lrrrrrrr@{}}
\toprule
\rowcolor{nsdigray}\textbf{Scheduler} & \textbf{Test} & \textbf{Rds.} & \textbf{Mem.} & \textbf{Comp.} & \textbf{Comm.} & \textbf{Lat.} & \textbf{Energy} \\
\rowcolor{nsdigray} & & & \textbf{(GB)} & \textbf{(s)} & \textbf{(MB)} & \textbf{(s)} & \textbf{(kJ)} \\
\midrule
\multicolumn{8}{@{}l}{\textbf{LLaMA-3-8B QLoRA}} \\
FedCS & 0.463 & 2.00 & 17.70 & 367.7 & 81.79 & 1,175.5 & 38.81 \\
Oort & 0.523 & 1.67 & 21.31 & 336.1 & 81.79 & 1,056.1 & 34.65 \\
PEDPC & 0.527 & 1.67 & 21.31 & 335.6 & 81.79 & 1,055.6 & 34.63 \\
\rowcolor{nsdigreen}TradeFL & 0.520 & 1.67 & 21.30 & 337.1 & 81.79 & 1,057.0 & 34.56 \\
\midrule
\multicolumn{8}{@{}l}{\textbf{LLaMA-3-8B LoRA}} \\
FedCS & 0.477 & 2.00 & 32.22 & 148.4 & 81.79 & 891.6 & 22.73 \\
Oort & 0.537 & 1.67 & 32.22 & 135.7 & 81.79 & 804.1 & 20.23 \\
PEDPC & 0.537 & 1.67 & 32.22 & 135.7 & 81.79 & 801.8 & 20.25 \\
\rowcolor{nsdigreen}TradeFL & 0.537 & 1.67 & 32.22 & 135.7 & 81.79 & 804.0 & 20.21 \\
\midrule
\multicolumn{8}{@{}l}{\textbf{DeepSeek-R1-Distill-LLaMA-8B LoRA}} \\
FedCS & 0.527 & 2.00 & 32.22 & 148.1 & 81.79 & 870.4 & 22.43 \\
Oort & 0.540 & 1.67 & 32.22 & 135.5 & 81.79 & 782.8 & 20.10 \\
PEDPC & 0.537 & 1.67 & 32.22 & 135.6 & 81.79 & 783.6 & 20.06 \\
\rowcolor{nsdigreen}TradeFL & 0.540 & 1.67 & 32.22 & 135.6 & 81.79 & 782.6 & 20.16 \\
\midrule
\multicolumn{8}{@{}l}{\textbf{Bio\_ClinicalBERT baseline}} \\
FedCS & 0.490 & 8.67 & 2.25 & 189.2 & 19,929.51 & 273.0 & 6.74 \\
Oort & 0.490 & 8.00 & 2.25 & 185.3 & 18,196.51 & 261.5 & 6.50 \\
PEDPC & 0.430 & 6.67 & 2.25 & 158.8 & 14,730.51 & 221.0 & 5.53 \\
\rowcolor{nsdigreen}TradeFL & 0.490 & 7.00 & 2.25 & 167.4 & 15,597.01 & 233.9 & 5.86 \\
\midrule
\multicolumn{8}{@{}l}{\textbf{Bio\_ClinicalBERT SplitFed}} \\
FedCS & 0.490 & 9.00 & 2.25 & 199.7 & 27,946.49 & 286.4 & 7.11 \\
Oort & 0.490 & 7.67 & 2.25 & 178.4 & 23,731.26 & 251.0 & 6.26 \\
PEDPC & 0.430 & 6.67 & 2.25 & 159.2 & 20,450.77 & 221.5 & 5.53 \\
\rowcolor{nsdigreen}TradeFL & 0.490 & 6.67 & 2.25 & 156.0 & 20,321.48 & 219.3 & 5.43 \\
\midrule
\multicolumn{8}{@{}l}{\textbf{Bio\_ClinicalBERT federated distillation}} \\
FedCS & 0.490 & 8.33 & 2.68 & 222.3 & 19,063.01 & 304.1 & 9.22 \\
Oort & 0.490 & 7.67 & 2.68 & 205.2 & 17,330.01 & 279.8 & 8.45 \\
PEDPC & 0.460 & 6.67 & 2.68 & 188.3 & 14,730.51 & 252.2 & 7.69 \\
\rowcolor{nsdigreen}TradeFL & 0.490 & 7.00 & 2.68 & 200.1 & 15,597.01 & 267.5 & 8.17 \\
\bottomrule
\end{tabular}%
}
\end{table}

\subsection{Robustness}

\subsubsection{Controlled Same-Model Comparison}

The cross-model results in the preceding subsections mix scheduling-relevant plan effects with differences in model architecture and task. We therefore isolate two groups that hold the backbone fixed: LLaMA-3-8B with LoRA or QLoRA, and Bio\_ClinicalBERT with full fine-tuning, SplitFed, or federated distillation. Table~\ref{tab:controlled_same_model} reports changes within these groups, using the first named plan as the treatment and the second as its same-model reference.

\begin{table*}[!t]
\centering
\caption{Controlled same-model deltas. Utility is absolute; resources are relative.}
\label{tab:controlled_same_model}
\small
\resizebox{\textwidth}{!}{%
\begin{tabular}{lrrrrrrrc}
\toprule
\rowcolor{nsdigray}\textbf{Treatment versus reference} & $\boldsymbol{\Delta}$\textbf{Val.} & $\boldsymbol{\Delta}$\textbf{Test} & $\boldsymbol{\Delta}$\textbf{Memory} & $\boldsymbol{\Delta}$\textbf{Compute} & $\boldsymbol{\Delta}$\textbf{Comm.} & $\boldsymbol{\Delta}$\textbf{Latency} & $\boldsymbol{\Delta}$\textbf{Energy} & \textbf{Feasible} \\
\midrule
LLaMA QLoRA versus LLaMA LoRA & $-0.0167$ & $-0.0333$ & $-28.9\%$ & $+146.7\%$ & $0.0\%$ & $+39.0\%$ & $+75.7\%$ & Both No \\
Bio\_ClinicalBERT SplitFed versus baseline & $+0.0167$ & $+0.0167$ & $-68.0\%$ & $-0.03\%$ & $+40.9\%$ & $+0.19\%$ & $+0.25\%$ & Both Yes \\
Bio\_ClinicalBERT distillation versus baseline & $+0.0167$ & $+0.0167$ & $-61.8\%$ & $+34.0\%$ & $0.0\%$ & $+19.9\%$ & $+49.7\%$ & Both Yes \\
\bottomrule
\end{tabular}%
}
\end{table*}

\begin{table*}[!t]
\centering
\caption{Full-participation results at 3, 10, and 50 clients. ``--'' denotes an unmeasured cell.}
\label{tab:full_participation_scalability}
\footnotesize
\resizebox{\textwidth}{!}{%
\begin{tabular}{llrrrrrrrr}
\toprule
\rowcolor{nsdigray}\textbf{Plan} & \textbf{Clients} & \textbf{Seeds} & \textbf{Test} & \textbf{Rounds} & \textbf{Memory (GB)} & \textbf{Compute (s)} & \textbf{Comm. (GB)} & \textbf{Latency (s)} & \textbf{Energy (kJ)} \\
\midrule
\rowcolor{nsdiblue}\multirow{3}{*}{Bio\_ClinicalBERT baseline} & 3 & 3 & 0.473 & -- & 7.02 & 257.8 & 51.99 & 437.3 & 14.62 \\
 & 10 & 3 & 0.453 & 20 & 7.00 & 454.9 & 173.30 & 825.3 & 19.46 \\
 & 50 & 3 & 0.467 & 20 & 7.25 & 599.2 & 866.50 & 2,122.8 & 33.04 \\
\midrule
\rowcolor{nsditeal}\multirow{3}{*}{Bio\_ClinicalBERT SplitFed} & 3 & 3 & 0.490 & -- & 2.25 & 257.7 & 73.23 & 438.1 & 14.65 \\
 & 10 & 3 & 0.477 & 20 & 2.25 & 456.4 & 208.73 & 837.8 & 19.73 \\
 & 50 & 3 & 0.490 & 20 & 2.25 & 601.4 & 901.93 & 2,104.9 & 32.86 \\
\midrule
\rowcolor{nsdiorange}\multirow{3}{*}{Bio\_ClinicalBERT distillation} & 3 & 3 & 0.490 & -- & 2.68 & 345.6 & 51.99 & 524.2 & 21.88 \\
 & 10 & 3 & 0.490 & 20 & 2.68 & 607.7 & 173.30 & 994.6 & 30.77 \\
 & 50 & 3 & 0.530 & 20 & 2.68 & 754.6 & 866.50 & 2,278.4 & 44.07 \\
\bottomrule
\end{tabular}
}
\end{table*}

Within LLaMA-3-8B, QLoRA reduces peak memory from 30,724 MiB to 21,857 MiB, a 28.9\% reduction relative to LoRA. The saving is accompanied by 146.7\% more compute time, 39.0\% higher latency, and 75.7\% more energy, while communication is unchanged at 78 MiB. Validation and test utility decrease by 0.0167 and 0.0333, respectively, and both plans remain infeasible under the configured limits. Because the backbone is fixed, this comparison provides stronger evidence that the observed memory--time--energy trade-off is consistent with an adaptation-plan effect rather than model architecture alone.

The Bio\_ClinicalBERT group shows a different but similarly stable trade-off. SplitFed reduces memory from 6,699 MiB to 2,144 MiB, or 68.0\%, and improves validation and test utility by 0.0167. Compute, latency, and energy remain within 0.3\% of the full-fine-tuning baseline, but communication increases by 40.9\%, from 49,582 MiB to 69,839 MiB. Federated distillation reduces memory by 61.8\% and achieves the same utility improvement without increasing communication, but requires 34.0\% more compute, 19.9\% more latency, and 49.7\% more energy. All three Bio\_ClinicalBERT plans are feasible. After controlling the backbone, no plan dominates every resource: SplitFed provides the lowest memory, the baseline provides the lowest time and energy, and distillation retains baseline communication while reducing memory.

\subsubsection{Full-Participation Scalability}

We compare the six existing federated plan profiles, each measured with three participating clients, with the available full-participation treatments at 10 and 50 clients. The centralized Qwen profile is excluded because it has no federated clients. In the population experiments, the implementation explicitly selects \texttt{range(num\_clients)}, so every client trains in every round; no greedy, TradeFL, independent, or random subset-selection policy is invoked. The updated plan-level records contain complete three-seed results at both 10 and 50 clients for all three Bio\_ClinicalBERT plans: baseline, SplitFed, and federated distillation. The three 8B language-model plans have no completed 10- or 50-client population runs. 

Table~\ref{tab:full_participation_scalability} reports all combinations and marks unmeasured cells explicitly.
The controlled comparisons are therefore the 10-to-50-client Bio\_ClinicalBERT treatments. For the baseline, increasing the population fivefold preserves test utility (0.453 to 0.467) and 20 completed rounds, while communication grows exactly fivefold, compute time by 1.32$\times$, latency by 2.57$\times$, and energy by 1.70$\times$. SplitFed similarly preserves utility (0.477 to 0.490) and 20 rounds; communication increases by 4.32$\times$, compute by 1.32$\times$, latency by 2.51$\times$, and energy by 1.67$\times$. Federated distillation improves test utility from 0.490 to 0.530 with 20 rounds at both scales; communication grows by 5.00$\times$, compute by 1.24$\times$, latency by 2.29$\times$, and energy by 1.43$\times$. These results show stable or improved task quality but identify communication and end-to-end latency as the principal scaling costs.

\section{Related Work}
\label{sec:discussion}

Classic FL methods address distributed optimization, statistical heterogeneity, client drift, and communication-efficient aggregation \cite{mcmahan2017communication,li2020fedprox,karimireddy2020scaffold,wang2020fednova,reisizadeh2020fedpaq}, while FedCS, TiFL, Oort, FedBalancer, and HeteroFL improve client selection under heterogeneous availability, speed, utility, and model capacity \cite{nishio2019fedcs,chai2020tifl,lai2021oort,shin2022fedbalancer,diao2021heterofl}. However, these approaches optimize FL in isolation, typically treating participation as binary and communication as the primary constraint. TradeFL instead coordinates FL with concurrent edge workloads through a shared resource-token ledger, allowing plans to be delayed, compressed, or resized under common compute, memory, energy, and bandwidth budgets.
Memory-management systems reduce execution costs through swapping, recomputation, tensor scheduling, and memory-aware planning \cite{rhu2016vdnn,wang2018superneurons,peng2020capuchin,huang2020swapadvisor,patil2022poet}, while LoRA, DistilBERT, BranchyNet, and FastBERT improve adaptation and inference efficiency \cite{hu2022lora,sanh2019distilbert,teerapittayanon2016branchynet,liu2020fastbert}. Fed-MedLoRA and Fed-MedLoRA+ further enable communication-efficient federated adaptation for multi-institutional medicine \cite{li2026fedmedlora}. These techniques provide useful candidate plans, but optimizing one module may consume resources required by another. TradeFL complements them by composing their alternatives, enforcing global constraints, and selecting among their cross-resource trade-offs.

\section{Conclusion}
\label{sec:conclusion}

This paper presented TradeFL, a coordination runtime that brings client selection, model adaptation, and execution placement into a shared decision process for federated edge systems. Its action contract exposes resource demands, dependencies, and hard requirements across independently developed policy modules. TradeFL composes compatible actions, filters infeasible plans, and uses Resource Tokens to compare the remaining choices under a common cost model. Execution feedback reconciles resource use and an audit trail connects each decision to its assumptions and outcome. Experiments across model plans, scheduling policies, online baselines, and client populations show how this structure makes constraint compliance and cross-resource trade-offs explicit, providing a foundation for composing specialized optimizers into coherent system-level decisions.

\bibliographystyle{plain}
\bibliography{references}

\end{document}